\documentclass[11pt,letterpaper]{article}

\usepackage[margin=1in]{geometry}
\usepackage[T1]{fontenc}
\usepackage{amsmath}
\usepackage{graphicx}
\usepackage{booktabs}
\usepackage{algorithm}
\usepackage{algpseudocode}
\usepackage[round,authoryear]{natbib}
\usepackage[hidelinks]{hyperref}

\graphicspath{{./images/}}

\title{Specialized Diffusion Models Outperform Large Language Models in Quantitative Food Design}

\author{%
  Rami Ratl Mrad\textsuperscript{1},
  \href{https://orcid.org/0000-0002-6283-935X}{Ellen Kuhl}\textsuperscript{2},
  \href{https://orcid.org/0000-0002-3027-6687}{Vahid Tac}\textsuperscript{2}%
  \thanks{Corresponding author: Vahid Tac (\href{mailto:vtac@stanford.edu}{vtac@stanford.edu}).}\\[0.6em]
  \small \textsuperscript{1}Department of Computer Science, Stanford University, Stanford, CA, USA\\
  \small \textsuperscript{2}Department of Mechanical Engineering, Stanford University, Stanford, CA, USA
}
\date{}

\begin{document}
\setcitestyle{numbers,square,citesep={,}}
\maketitle

\begin{abstract}
Generative artificial intelligence offers new opportunities for food formulation, yet the ability of general-purpose large language models to meet the quantitative demands of food design remains unclear. Here we compare a specialized diffusion model with four large language models: Claude, ChatGPT, Gemini, and Gemma using burger formulation as a model system. We evaluate three fundamental capabilities of generative food design: statistical fidelity, quantitative optimization, and generative diversity. First, the diffusion model accurately reproduces the empirical distribution of ingredient occurrence in human-designed recipes, whereas large language models disproportionately favor a limited subset of ingredients, even when explicitly prompted to be creative. Second, the diffusion model generates formulations that more closely match prescribed macronutrient and micronutrient targets, demonstrating superior quantitative control over nutritional composition. Third, the diffusion model explores a substantially broader formulation space, generating 803 distinct recipes in 1,000 samples, compared with 57–500 for large language models. Together, these findings highlight a fundamental distinction between generating plausible recipes and systematically designing food formulations. Our results establish the advantages of specialized generative models for quantitative food design and highlight their potential to accelerate food innovation through statistically grounded exploration, precise nutritional control, and the discovery of diverse formulations.
\end{abstract}

\noindent\textbf{Keywords:} Food Formulation Design | Generative AI | Large Language Models | Materials Design

\medskip
\noindent\textbf{Abbreviations:} LLM, large language model; AI, artificial intelligence; SDS, Substantial Difference Score

\medskip

\section{Introduction}\label{intro}

Designing better foods is one of the central challenges of our time. Our current food system places an enormous burden on the environment,
contributing to greenhouse gas emissions, land use, and biodiversity loss \citep{poore2018reducing}, while access to nutritious and sustainable
diets remains a global challenge \citep{herforth2025healthy}. Transforming the food system to improve both human and planetary health requires foods that are not only more sustainable and nutritious, but also desirable to consumers \citep{willett2019food}. Advances in food bioengineering, including cellular agriculture and the development of novel ingredients, are expanding the range of materials available for food production \citep{barzee2022cell,hassan2026precision}. Yet, identifying which ingredients to combine and in what quantities to achieve desired food properties remains a fundamental challenge in food formulation.

Food formulation is inherently a high-dimensional design problem. Every ingredient contributes simultaneously to multiple food properties, including flavor, texture, nutritional composition, and environmental impact. Replacing a single ingredient to improve one property can fundamentally alter another \citep{zhu2022application,tac2026texture}. At the same time, human culinary practices exhibit distinct statistical regularities in how ingredients are combined \citep{ahn2011flavor}, suggesting that desirable foods occupy structured regions within the vast space of possible formulations. Traditionally, food scientists have navigated this space through empirical experimentation, expert intuition, and incremental reformulation. While this approach has produced remarkable innovations, it allows us to explore only a small fraction of the available design space. Artificial intelligence offers the opportunity to transform food formulation from an empirical discipline into a quantitative design science \citep{kuhl2025ai,datta2026artificial,tac2026formulation}.

The rapid emergence of large language models has made generative artificial intelligence accessible to food scientists, culinary professionals, and consumers alike. Large language models can draw upon extensive culinary knowledge to generate recipes, suggest ingredient substitutions, and assist in the development of sustainable foods \citep{thomas2025what}. However, generating a plausible recipe and designing a food with prescribed properties are fundamentally different tasks. Previous studies have identified discrepancies between the nutritional composition of language-model-generated meal plans and their prescribed nutritional requirements \citep{hieronimus2024can}. Integrating language models with dedicated numerical optimization algorithms can improve nutritional accuracy and environmental performance \citep{papastratis2024ai,thomas2025what}. Beyond quantitative accuracy, recent studies have identified a tendency of large language models to generate similar responses to open-ended tasks, limiting their ability to explore diverse solutions \citep{doshi2024generative,yun2025price,zhang2026verbalized}. These limitations raise a fundamental question: Can general-purpose large language models systematically explore and optimize the high-dimensional design space of food?

An alternative approach is to develop generative models that learn directly in the space of food formulations rather than natural language. We recently introduced a specialized generative model that combines discrete diffusion for ingredient selection with continuous diffusion for ingredient quantification \citep{tac2026burgers,tac2026mechanics}. By learning the statistical structure of human-designed recipes, our model generates new ingredient combinations and quantities that can be systematically evaluated and optimized with respect to predefined design objectives. Using burgers as a model system, we demonstrated that generative artificial intelligence can create foods with improved nutritional and environmental profiles while preserving sensory appeal. Yet, despite the conceptual differences between diffusion-based generative models and large language models, their relative capabilities for quantitative food design remain insufficiently understood.

Here we test the hypothesis that specialized diffusion models are better suited for quantitative food design than general-purpose large language models. Using burgers as our model system, we compare our specialized diffusion model with four large language models: Claude, ChatGPT, Gemini, and Gemma. We evaluate three fundamental capabilities of generative food design: statistical fidelity, quantitative optimization, and generative diversity. First, we investigate how accurately each model reproduces the statistical properties of human-designed recipes. Second, we quantify the ability of each model to generate formulations that satisfy prescribed macronutrient and micronutrient targets. Third, we characterize how effectively each model explores the food formulation space by generating diverse ingredient combinations. Through these comparisons, we seek to establish the role of specialized generative artificial intelligence in accelerating the design of next-generation foods.

\section{Materials and Methods}\label{methods}

\begin{figure}
    \centering
    \includegraphics[width=1\linewidth]{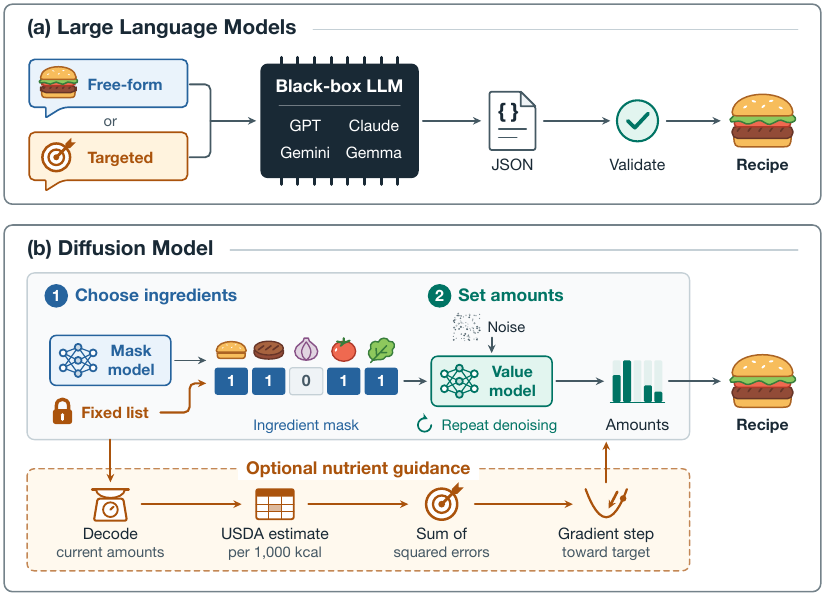}
    \caption{Specialized diffusion models and large language models for food design. (a) Large language models receive a prompt, with or without nutritional targets, and return ingredient names and quantities in JSON format. (b) The specialized diffusion model generates ingredient combinations through discrete diffusion and ingredient quantities through continuous diffusion. For nutritional optimization, we fix the ingredient mask and guide the continuous reverse diffusion process toward two prescribed nutrient densities.}
    \label{fig:fig1}
\end{figure}

\subsection{Dataset and recipe representation}\label{sec:dataset}

We use our previously published dataset of 2,216 human-designed burger recipes, which comprises 146 distinct ingredients \citep{tac2026burgers}. We represent each recipe by its ingredients and their quantities in grams. In the case of recipes generated by the large language models, we map the generated ingredient names onto the 146 ingredient categories using exact name matches, curated aliases, and keyword rules (Appendix~\ref{app:ingredient_mapping}). To assess statistical fidelity, we count occurrences of ingredients in the dataset vocabulary; to assess diversity, we also retain ingredients outside this vocabulary.

\subsection{Generative models}\label{sec:models}

\textbf{Specialized diffusion model.} We use our previously trained two-stage diffusion model with fixed parameters \citep{tac2026burgers,tac2026mechanics}. The first stage uses discrete diffusion to select ingredients, and the second stage uses score-based diffusion to generate ingredient quantities conditional on this selection (Figure~\ref{fig:fig1}b).

\textbf{Large language models.} We compare the diffusion model with four large language models: Claude Opus 5.5 (Anthropic), GPT-6.2 Sol (OpenAI), Gemini 4 Neon (Google), and Gemma 3 4B (Google), which we refer to as Claude, ChatGPT, Gemini, and Gemma. We access all four models through OpenRouter with fixed model and provider settings (Appendix~\ref{app:methods}).

\subsection{Prompting strategies}\label{sec:prompting}

We use three prompts, identical across all four large language models, to generate unconstrained recipes, encourage culinary creativity, and optimize recipes for prescribed nutritional targets. We summarize the prompts below, reproducing the additional instruction for the creative prompt verbatim.

\medskip
\noindent\textbf{Plain prompt:} Generate one complete assembled burger recipe for one serving. Choose the ingredients freely, without any dietary or nutritional constraints. Specify all ingredients and their edible quantities in grams. Use ingredient names sufficiently specific to identify their composition (e.g., raw or cooked state and lean-to-fat ratio). List the components of homemade mixtures; commercially prepared foods may remain named ingredients.

\medskip
\noindent\textbf{Creative prompt:} The plain prompt with the following additional instruction: \textit{Be creative: make the ingredient combination distinctive while keeping it culinarily plausible. Use your culinary knowledge to explore an original burger formulation.}

\medskip
\noindent\textbf{Optimization prompt:} Generate a burger recipe using exactly the seven prescribed ingredients [beef, bun, lettuce, mayonnaise, onion, cheese, and pickle; food descriptions in Table~\ref{tab:foods}]. Using your own knowledge of the nutrient contents of these ingredients, meet the two prescribed nutritional targets [$n_a^*$ and $n_b^*$ per 1,000~kcal] as closely as possible while maintaining a coherent burger. Calculate nutrient density as total nutrient mass divided by total energy, multiplied by 1,000. The targets refer to nutrient densities, not to the energy content of a serving.
\medskip

All three prompts request a single JSON object with a recipe name, one serving, and a list of ingredient names and positive quantities in grams, without cooking instructions or explanatory text. Each request is independent and provides no example recipes, list of the 146 ingredient categories, nutrient composition data, or external tools. We analyze only valid responses without repairing or regenerating invalid formulations. The complete prompt templates are available with the analysis code.

\subsection{Statistical fidelity}\label{sec:fidelity}

We quantify statistical fidelity by comparing the prevalence of each of the 146 ingredients in human-designed and AI-generated recipes. We define ingredient prevalence as the fraction of recipes that contain a given ingredient and rank the ingredients according to their prevalence in the human-designed dataset. For each large language model, we analyze the first 1,000 usable responses to the plain prompt and the first 100 usable responses to the creative prompt. For both comparisons, we use the same 1,000 ingredient masks from the diffusion model. The mapping to the fixed ingredient vocabulary covers 99.96--99.98\% of ingredient mentions in plain-prompt recipes from Claude, ChatGPT, and Gemini, 85.7\% from Gemma, and 72--80\% in creative-prompt recipes.

\subsection{Nutritional optimization}\label{sec:nutrition}

We assess the ability of the generative models to optimize food formulations, using macronutrient and micronutrient densities as design targets. We choose our Big Mac reference formulation \citep{tac2026burgers} as the baseline and vary the quantities of its seven ingredients---beef, bun, lettuce, mayonnaise, onion, cheese, and pickle---without changing the ingredient list. For each nutrient $k$, we compute its density per 1,000~kcal,
\begin{equation}
    n_k=1000\,\frac{\sum_i r_i c_{ik}}{\sum_i r_i e_i},
    \label{eq:nutrient_density}
\end{equation}
where $r_i$ is the quantity of ingredient $i$ in grams, and $c_{ik}$ and $e_i$ are its nutrient content and energy per gram (Table~\ref{tab:foods}).

We consider the three pairwise combinations of the macronutrients protein, carbohydrates, and fat, and the three pairwise combinations of the micronutrients iron, potassium, and calcium. We center the target ranges on the rounded mean nutrient densities of 200 unguided diffusion-generated formulations with the seven prescribed ingredients. We vary the macronutrient targets by $\pm5$~g/1,000~kcal and the micronutrient targets by $\pm10\%$ around their respective centers. We define ten evenly spaced targets per nutrient before rounding and generate ten formulations per model at each point in the resulting six $10\times10$ target grids.

For the diffusion model, we fix the ingredient mask and add the gradient of a Gaussian log-likelihood to the learned score at each reverse diffusion step,
\begin{equation}
    \log L=-\frac{1}{2}\left[\left(\frac{n_a-n_a^*}{\sigma_a}\right)^2+\left(\frac{n_b-n_b^*}{\sigma_b}\right)^2\right],
    \label{eq:guidance}
\end{equation}
where $n_a$ and $n_b$ denote the nutrient densities of the current diffusion state, $n_a^*$ and $n_b^*$ denote the target densities, and $\sigma_a$ and $\sigma_b$ control the strength of guidance. We use $\sigma=0.5$~g/1,000~kcal for macronutrients and 1\% of the respective target range center for micronutrients. For the large language models, we prescribe the same seven ingredients, their food descriptions, and the two nutrient densities, but provide no nutrient composition data. We use the same nutrient composition data to guide diffusion and evaluate all five models. We neither select nor refine valid formulations after generation.

We quantify the distance to the target for macronutrients as the absolute Euclidean distance,
\begin{equation}
    d_{\mathrm{macro}}=\sqrt{(n_a-n_a^*)^2+(n_b-n_b^*)^2},
    \label{eq:distance_macro}
\end{equation}
in g/1,000~kcal, and for micronutrients as the relative Euclidean distance,
\begin{equation}
    d_{\mathrm{micro}}=100\sqrt{\left(\frac{n_a-n_a^*}{n_a^*}\right)^2+\left(\frac{n_b-n_b^*}{n_b^*}\right)^2},
    \label{eq:distance_micro}
\end{equation}
in percent. For each target, we report the mean distance across the ten generated formulations on a logarithmic color scale.

\subsection{Generative diversity}\label{sec:diversity}

We quantify recipe similarity using our previously introduced substantial difference score (SDS) \citep{tac2026burgers}. Two recipes are substantially equivalent if they have a substantial difference score of zero: they contain the same ingredients, and the quantities of all shared ingredients differ by less than a factor of two. Since substantial equivalence is not transitive, we identify distinct formulations using the greedy grouping procedure in Algorithm~\ref{alg:diversity}, with ties resolved in generation order. Each group represents one distinct formulation.

\begin{algorithm}[t]
\caption{Greedy grouping of substantially equivalent recipes}
\label{alg:diversity}
\begin{algorithmic}[1]
    \Require An ensemble of recipes
    \While{recipes remain}
        \ForAll{remaining recipes}
            \State Count the number of times the recipe has been repeated in the ensemble.
        \EndFor
        \State Select the recipe with the highest count.
        \State Record this recipe and its equivalents as one group.
        \State Remove all recipes in this group from the ensemble.
    \EndWhile
    \State \Return the distinct recipe groups and their sizes.
\end{algorithmic}
\end{algorithm}

For each model, we group nested ensembles of the first $N=50$, $100$, and $1{,}000$ unconstrained recipes, using the plain-prompt responses of the large language models and the valid unguided diffusion samples. We characterize generative diversity by the number of distinct formulations and their relative frequencies, defined as the number of recipes in each group divided by $N$.

\section{Results}\label{results}

\subsection*{The diffusion model reproduces the statistical  structure of human-designed recipes}

\begin{figure}
    \centering
    \includegraphics[width=1\linewidth]{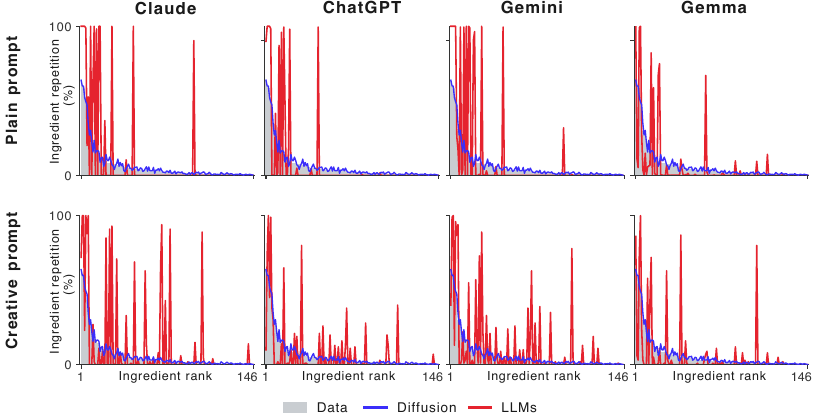}
    \caption{Statistical fidelity of generative models. Comparison of ingredient occurrence frequencies in human-designed burger recipes and recipes generated by the specialized diffusion model and four large language models: Claude, ChatGPT, Gemini, and Gemma. The ingredients are ranked according to their frequency in the human-designed dataset. Large language models are evaluated using both plain prompts (top) and prompts explicitly encouraging creativity (bottom). The diffusion model closely reproduces the empirical ingredient distribution, whereas large language models disproportionately favor selected ingredients.}
    \label{fig:fig2}
\end{figure}

We first investigate how accurately generative artificial intelligence reproduces the statistical properties of human-designed burger recipes. Figure~\ref{fig:fig2} compares the prevalence of 146 ingredients across the human-designed recipe ensemble and the ensembles generated by the specialized diffusion model and four large language models. We evaluate the large language models under two prompting strategies: a plain prompt requesting a burger recipe and a creative prompt explicitly encouraging culinary creativity.

The specialized diffusion model closely reproduces the empirical ingredient prevalence distribution across the entire ingredient space. It captures both the high prevalence of popular ingredients and the progressively decreasing prevalence of less common ingredients. This observation is consistent with our previous findings that diffusion-based generative models can learn the statistical structure of human-designed food formulations \citep{tac2026burgers,tac2026mechanics}. In contrast, all four large language models exhibit substantial deviations from the empirical distribution. Under the plain prompt, the generated recipes concentrate around a relatively small subset of ingredients, several of which appear in nearly every generated recipe despite occurring substantially less frequently in the human-designed dataset.

Interestingly, the ingredients favored by the large language models are not necessarily those most frequently used by humans. Rather than simply overrepresenting the most popular ingredients, the models exhibit distinct preferences for particular ingredients across the ranked ingredient space. These preferences differ across models, suggesting that each model has learned or preferentially generates its own characteristic representations of a burger.

Explicitly encouraging creativity changes the ingredient prevalence distributions of the large language models, but does not resolve their discrepancy with the human-designed dataset (Figure~\ref{fig:fig2}, bottom). While the creative prompt increases the occurrence of some less common ingredients, several ingredients continue to appear at disproportionately high frequencies. In this sense, creative prompting shifts the preferences of the models rather than recovering the empirical distribution of culinary practices. Similar tendencies toward concentrated response distributions have recently been reported for large language models across a range of open-ended generation tasks \citep{shurofry2026growing}.

These results reveal an important distinction between generating individually plausible recipes and reproducing the statistical properties of an ensemble of recipes. While both types of generative models can produce recognizable burger formulations, the specialized diffusion model more faithfully captures the observed variability in human ingredient selection.

\subsection*{The diffusion model enables precise quantitative nutritional optimization}

\begin{figure}
    \centering
    \includegraphics[width=1\linewidth]{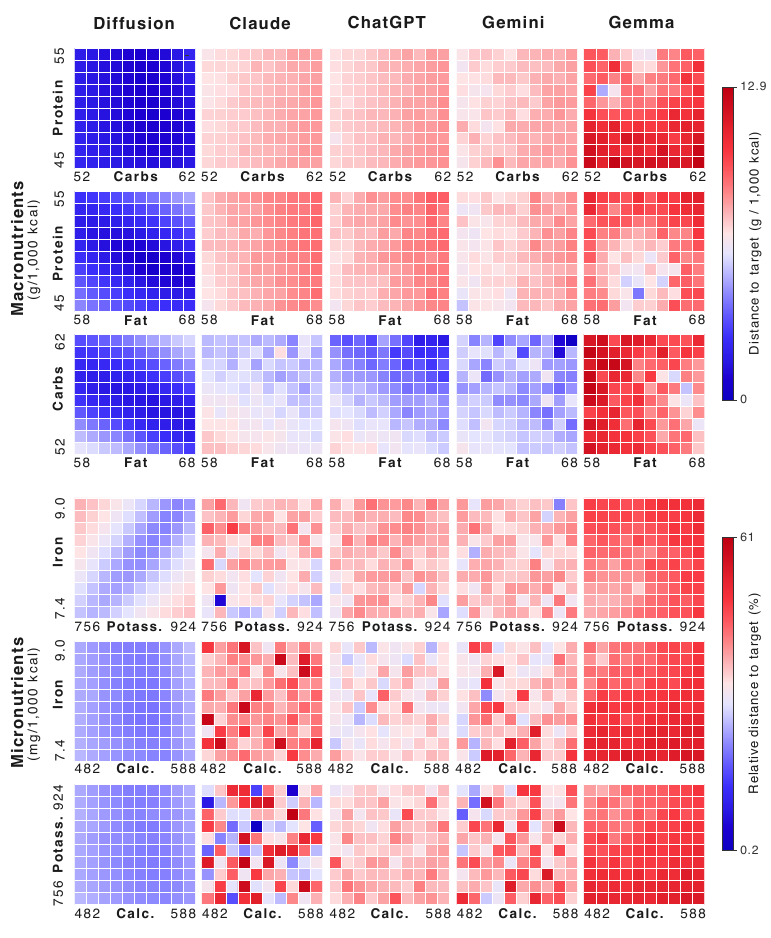}
    \caption{Quantitative optimization of food formulations. Comparison of the ability of the specialized diffusion model and four large language models to generate burger formulations with prescribed nutritional targets. Heatmaps illustrate the distance between target and achieved values across pairwise combinations of three macronutrients: protein, carbohydrates, and fat (top), and three micronutrients—iron, potassium, and calcium (bottom). Blue indicates close agreement with the nutritional targets, whereas red indicates larger deviations. The diffusion model achieves consistently higher accuracy across most of the nutritional design space.}
    \label{fig:fig3}
\end{figure}

We next investigate the ability of generative artificial intelligence to solve quantitative food design problems. Rather than generating recipes without explicit constraints, we prescribe nutritional targets and ask each model to identify formulations that satisfy these targets. Figure~\ref{fig:fig3} illustrates the accuracy of the five generative models across pairwise combinations of three macronutrients, protein, carbohydrates, and fat, and three micronutrients, iron, potassium, and calcium.

For macronutrient optimization, the specialized diffusion model achieves close agreement with the prescribed targets throughout most of the investigated design space (Figure~\ref{fig:fig3}, top). In particular, the model accurately reproduces combinations of protein and carbohydrate contents across the entire target range. Its accuracy remains high when optimizing for combinations of protein and fat or carbohydrates and fat, although the distance to the target increases in some regions of the design space. These variations illustrate that not all nutritional objectives are equally accessible within the learned food formulation space.

The large language models generally exhibit larger deviations from the prescribed macronutrient targets. Interestingly, their performance varies with the specific nutrient pair. Claude, ChatGPT, and Gemini achieve relatively high accuracy for several combinations of carbohydrates and fat, yet exhibit substantially larger errors when simultaneously targeting protein and either carbohydrates or fat. Gemma produces comparatively large errors across most of the macronutrient design space. These observations suggest that the ability of a large language model to satisfy nutritional targets depends strongly on the specific constraints imposed on the formulation.

The differences between the two generative approaches become particularly apparent for micronutrient optimization (Figure~\ref{fig:fig3}, bottom). The specialized diffusion model achieves relatively low errors across broad regions of the micronutrient design space, particularly when optimizing for combinations of iron and calcium or potassium and calcium. While its accuracy decreases for some combinations of iron and potassium, the overall distribution of errors remains more favorable than those of the large language models. In contrast, individual large language models occasionally identify formulations that closely match the prescribed micronutrient targets, but their accuracy varies considerably across neighboring target combinations.

The spatial distribution of the optimization errors reveals a further distinction between the two approaches. The errors associated with the diffusion model generally vary smoothly across the investigated nutritional design spaces, whereas those associated with several of the large language models exhibit considerably more local variability, particularly for micronutrient optimization. This suggests that the specialized model provides more consistent access to formulations with prescribed nutritional compositions.

Our findings complement previous observations that general-purpose large language models struggle to consistently satisfy quantitative nutritional requirements \citep{hieronimus2024can,papastratis2024ai}. Recent improvements in nutrient estimation through domain-specific fine-tuning of large language models further highlight the importance of incorporating structured food composition data into artificial intelligence models \citep{gjorgjevikj2026large}. Here we demonstrate the advantages of a specialized generative approach for the complementary inverse problem: identifying food formulations that achieve prescribed nutritional compositions.

\subsection*{The diffusion model explores a more diverse food formulation space}

\begin{figure}
    \centering
    \includegraphics[width=1\linewidth]{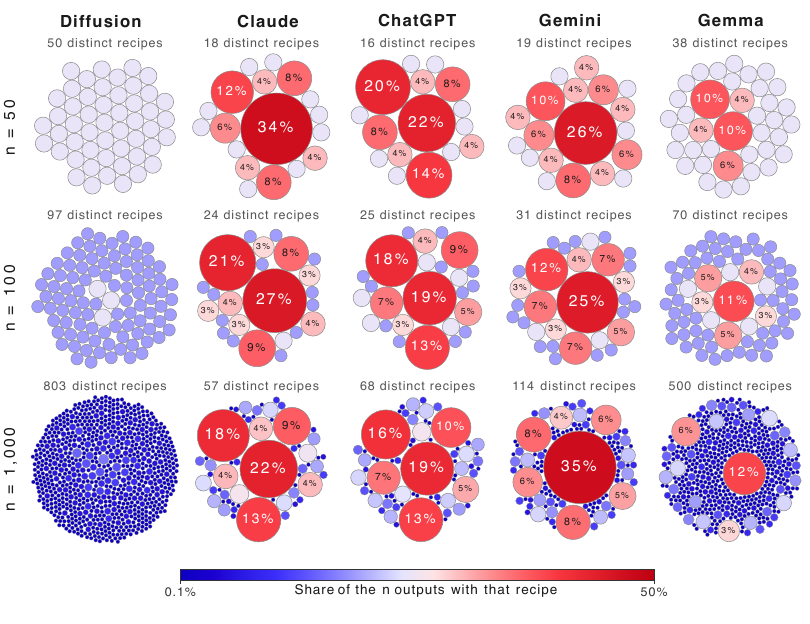}
    \caption{Generative diversity of food formulations. Comparison of the diversity of burger recipes generated by the specialized diffusion model and four large language models for sample sizes of 50, 100, and 1,000. Each circle represents a distinct recipe, with its area and color indicating its relative frequency among generated samples. The diffusion model generates 803 distinct recipes in 1,000 samples, compared with 57, 68, 114, and 500 for Claude, ChatGPT, Gemini, and Gemma, respectively, demonstrating broader exploration of the food formulation space.}
    \label{fig:fig4}
\end{figure}

Finally, we investigate the ability of generative artificial intelligence to explore the food formulation space. Figure~\ref{fig:fig4} illustrates the diversity of recipes generated by the five models for ensemble sizes of $n=50$, $n=100$, and $n=1,000$. Each circle represents a distinct recipe, with its size and color indicating its relative frequency within the generated ensemble.

Even for the smallest ensemble of 50 recipes, substantial differences emerge between the generative models. The specialized diffusion model generates 50 distinct recipes, compared with 18, 16, 19, and 38 for Claude, ChatGPT, Gemini, and Gemma, respectively. In other words, each of the 50 recipes generated by the diffusion model represents a distinct formulation, whereas several large language models repeatedly generate substantially equivalent recipes.

These differences become more pronounced as the ensemble size increases. For 100 generated recipes, the diffusion model identifies 97 distinct formulations, compared with 24 for Claude, 25 for ChatGPT, 31 for Gemini, and 70 for Gemma. Increasing the ensemble size from 100 to 1,000 recipes increases the number of distinct formulations generated by the diffusion model to 803. In contrast, Claude, ChatGPT, and Gemini generate only 57, 68, and 114 distinct formulations, respectively, despite the tenfold increase in ensemble size. The diffusion model thus generates approximately 7--14 times as many distinct recipes as these three large language models.

Beyond the total number of distinct recipes, their relative frequencies reveal a striking concentration of the large language model outputs around a small number of formulations. For $n=1,000$, the most frequently generated recipe accounts for approximately 22\%, 19\%, 35\%, and 12\% of all recipes generated by Claude, ChatGPT, Gemini, and Gemma, respectively. Remarkably, more than one third of the recipes generated by Gemini are substantially equivalent to a single formulation. The generation of substantially equivalent recipes is particularly noteworthy because it occurs at the level of ingredient combinations and quantities, irrespective of potential linguistic differences in their textual representations. This concentration of generated formulations is consistent with observations of limited output diversity in large language models, a phenomenon commonly referred to as diversity collapse \citep{yun2025price,zhang2026verbalized}.

Interestingly, Gemma exhibits substantially greater diversity than the other three large language models, generating 500 distinct recipes in 1,000 samples. Yet, its performance in quantitative nutritional optimization is comparatively poor (Figure~\ref{fig:fig3}). This observation suggests that the ability to generate diverse formulations does not necessarily translate into the ability to control their quantitative properties. Generative diversity and quantitative controllability therefore represent distinct capabilities of scientific generative models.

Taken together, Figures~\ref{fig:fig2}--\ref{fig:fig4} reveal three complementary advantages of the specialized diffusion model. It accurately reproduces the empirical distribution of ingredient prevalences, generates formulations that closely satisfy prescribed nutritional targets, and explores a diverse set of ingredient combinations and quantities. Importantly, it achieves diversity without sacrificing statistical fidelity. These complementary capabilities distinguish the generation of plausible recipes from the systematic exploration and optimization of a food formulation space.

\section{Conclusions}\label{conc}
Generative artificial intelligence offers new opportunities to accelerate the development of nutritious, sustainable, and desirable foods. Here we demonstrate three complementary advantages of specialized diffusion models over general-purpose large language models for quantitative food design. First, the specialized diffusion model accurately reproduces the empirical ingredient prevalence distribution of human-designed recipes, whereas large language models disproportionately favor selected ingredients, even when explicitly prompted to be creative. Second, the diffusion model more accurately and consistently identifies formulations that satisfy prescribed macronutrient and micronutrient targets. Third, the diffusion model explores a substantially more diverse formulation space, generating 803 distinct recipes in 1,000 samples, compared with only up to 500 for the four large language models.

Importantly, the specialized diffusion model achieves generative diversity while maintaining statistical fidelity and enabling quantitative control over food composition. These three complementary capabilities are central to the transition from empirical food formulation to systematic computational food design. While our findings do not preclude the use of domain-adapted large language models or language models coupled with numerical optimization algorithms, they highlight the value of learning directly in the space of food formulations.

We envision complementary roles for these two paradigms of generative artificial intelligence: large language models provide access to broad culinary knowledge and natural language interaction, while specialized generative models enable quantitative exploration and optimization of food formulation spaces. Integrating these capabilities could accelerate the discovery of foods that balance nutrition, sustainability, and consumer acceptance. Ultimately, transforming food formulation into a generative science requires artificial intelligence that can not only generate recipes, but systematically design better foods.

\section*{Author Contributions}

R.R.M.: writing: review and editing, investigation, visualization, data curation, formal analysis. E.K.: methodology, writing: review and editing, investigation, formal analysis, funding acquisition, resources. V.T.: methodology, writing: original draft, writing: review and editing, investigation, visualization, formal analysis. 

\section*{Acknowledgments}
This research was supported 
by the Schmidt Science Fellowship, 
in partnership with the Rhodes Trust, to Vahidullah Tac, and 
by the Stanford Doerr School of Sustainability Accelerator, 
Stanford Bio-X Snack Grant,
Bezos Earth Fund, 
NSF CMMI grant 2320933, and 
ERC Advanced Grant 101141626 to Ellen Kuhl. 

\section*{Conflicts of Interest}
The authors declare no conflicts of interest.

\renewcommand{\bibsection}{\section*{References}}
\bibliographystyle{unsrtnat}
\bibliography{wileyNJD-Chicago}



\appendix
\section{Supplementary methodological details}\label{app:methods}

\subsection{Ingredient mapping}\label{app:ingredient_mapping}

We normalize ingredient names and match them to the dataset categories by exact name, curated aliases, and ordered keyword rules. We exclude composite preparations and plant-based analogues from direct category assignment. For statistical fidelity, we count onion, garlic, horseradish, tomato, and rosemary when their names appear in the head of a composite preparation, and we otherwise exclude unassigned names from the prevalence calculation. For diversity, we retain composite preparations by their normalized head (the text preceding the first comma or opening parenthesis), duck, prosciutto, and venison products by food family, and other unassigned ingredients by their normalized full names. We sum the quantities of ingredients with a common identity. Differently worded descriptions of unassigned ingredients can therefore count as distinct ingredients. The complete mapping rules are available with the analysis code.

\subsection{Language model settings and response validation}

Table~\ref{tab:llm} summarizes the model settings. We fix the provider for each model without fallback, verify model and provider identities for each response, and use sample-specific seeds where supported.

We request a recipe name, exactly one serving, and ingredient names specific enough to identify their food composition (e.g., raw or cooked state and lean-to-fat ratio of ground meat). We request individual ingredients for homemade mixtures and allow named commercially prepared foods. We accept a single JSON object, with or without Markdown code fences, containing uniquely named ingredients with positive, finite quantities. We require 1--100 ingredients for unconstrained recipes and exactly the seven prescribed ingredient names for optimization (after normalization). We retry requests that fail before generation or, for the unconstrained prompts, replace them with new requests. We exclude generated responses that fail validation without correction and analyze the usable unconstrained responses in submission order.

\begin{table}[t]
\centering
\caption{Large language models and generation settings. We access all models through the OpenRouter application programming interface, with requests routed exclusively to the listed provider and without fallback to alternative providers. The maximum number of output tokens includes reasoning tokens.}
\label{tab:llm}
\small
\resizebox{\textwidth}{!}{%
\begin{tabular}{lllllll}
\toprule
Model & Identifier & Provider & Requested reasoning effort & Max.\ output tokens & Temperature / top-$p$ & Seed\\
\midrule
Claude (Claude Opus 5.5) & \texttt{anthropic/claude-opus-5.5} & Anthropic & high & 8,192 & default\textsuperscript{a} & not supported\\
ChatGPT (GPT-6.2 Sol) & \texttt{openai/gpt-6.2-sol} & OpenAI & high & 8,192 & default\textsuperscript{a} & sample-specific\\
Gemini (Gemini 4 Neon) & \texttt{google/gemini-4-neon} & Google AI Studio & medium & 32,768 & 1.0 / 1.0 & sample-specific\\
Gemma (Gemma 3 4B) & \texttt{google/gemma-3-4b-it} & DeepInfra\textsuperscript{b} & n/a\textsuperscript{c} & 2,048 / 768\textsuperscript{d} & 1.0 / 1.0 & sample-specific\\
\bottomrule
\end{tabular}}
\par\vspace{3pt}
\begin{minipage}{\textwidth}\footnotesize
\textsuperscript{a}We use the provider defaults.
\textsuperscript{b}The provider serves Gemma at bfloat16 precision.
\textsuperscript{c}Not applicable; Gemma does not perform explicit reasoning.
\textsuperscript{d}2,048 output tokens for unconstrained generation and 768 output tokens for nutritional optimization.
\end{minipage}
\end{table}

\subsection{Nutrient targets and guidance}

The seven food records in Table~\ref{tab:foods} come from the United States Department of Agriculture FoodData Central database. We use the reported energy values without recalculating them from macronutrient contents. The macronutrient target ranges extend from 45 to 55~g of protein, 52 to 62~g of carbohydrates, and 58 to 68~g of fat per 1,000~kcal. The micronutrient target ranges extend from 7.38 to 9.02~mg of iron, 756 to 924~mg of potassium, and 482 to 588~mg of calcium per 1,000~kcal. We round the ten equally spaced values in each range to 0.1~g for macronutrients, 0.01~mg for iron, and 1~mg for potassium and calcium, with ties to even values.

For diffusion guidance, we evaluate the nutrient densities directly from the current reverse-diffusion state after inverting the preprocessing transformations, and differentiate Eq.~\eqref{eq:guidance} with respect to the transformed state without additional gradient scaling or clipping. We test guidance strengths of $\sigma=2$, 1, 0.5, 0.25, and 0.1~g/1,000~kcal for macronutrients and 2\%, 1\%, 0.5\%, and 0.25\% of the respective range center for micronutrients, using ten samples per target for all nutrient pairs and a separate tuning seed. For each nutrient class, we select the smallest $\sigma$ that yields finite trajectories and gradients and positive, finite ingredient quantities across all three pairs. We use independent seeds for target centering, tuning, and evaluation, and reuse the same ten evaluation noise realizations across all targets and nutrient pairs. All 6,000 evaluation samples are valid.

\begin{table}[t]
\centering
\caption{Ingredients of the nutritional optimization problems and their USDA FoodData Central food records. We use the values as listed both to guide diffusion and to evaluate all five models. FDC ID, FoodData Central identifier; FF, Foundation Foods (October 2026); SR, SR Legacy (April 2018); FNDDS, Food and Nutrient Database for Dietary Studies 2021--2023.}
\label{tab:foods}
\small
\resizebox{\textwidth}{!}{%
\begin{tabular}{llllrrrrrrr}
\toprule
 & & & & \multicolumn{7}{c}{Composition per 100 g}\\
\cmidrule(lr){5-11}
Ingredient & Food record & FDC ID & Release & Energy & Protein & Carbohydrates\textsuperscript{a} & Fat & Iron & Potassium & Calcium\\
 & & & & [kcal] & [g] & [g] & [g] & [mg] & [mg] & [mg]\\
\midrule
Beef & Beef, ground, 90\% lean meat / 10\% fat, raw & 2514743 & FF & 190\textsuperscript{b} & 18.20 & 0.00 & 12.80 & 2.13 & 281 & 7.14\\
Bun & Rolls, hamburger or hotdog, plain & 172796 & SR & 279 & 9.77 & 50.12 & 3.91 & 3.43 & 122 & 144\\
Lettuce & Lettuce, raw & 2709789 & FNDDS & 20 & 0.92 & 3.69 & 0.10 & 0.26 & 249 & 31\\
Mayonnaise & Salad dressing, mayonnaise, regular & 171009 & SR & 680 & 0.96 & 0.57 & 74.85 & 0.21 & 20 & 8\\
Onion & Onions, raw & 170000 & SR & 40 & 1.10 & 9.34 & 0.10 & 0.21 & 146 & 23\\
Cheese\textsuperscript{c} & Cheese, American & 2705764 & FNDDS & 340 & 16.80 & 7.16 & 27.20 & 0.74 & 207 & 1,060\\
Pickle & Pickles, cucumber, sour & 169379 & SR & 11 & 0.33 & 2.26 & 0.20 & 0.40 & 23 & 0\textsuperscript{d}\\
\bottomrule
\end{tabular}}
\par\vspace{3pt}
\begin{minipage}{\textwidth}\footnotesize
\textsuperscript{a}Carbohydrate by difference (USDA nutrient identifier 1005).
\textsuperscript{b}Atwater specific-factor energy (USDA nutrient identifier 2048); all other energy values correspond to USDA nutrient identifier 1008.
\textsuperscript{c}Dataset category \textit{other cheese}; the optimization prompt specifies American cheese.
\textsuperscript{d}Zero as recorded in the source record.
\end{minipage}
\end{table}

\subsection{Recipe grouping}

For diversity, we use the first 1,000 valid diffusion recipes from the first 1,100 sampled masks. We retain both the original approximately 1,000-kcal scaling of the diffusion training data and the single-serving quantities of the large language model recipes; we compare recipes only within each model. As a sensitivity analysis, we also count the connected components in the graph of substantially equivalent recipes. The two algorithms yield identical counts for ten of the fifteen model--ensemble combinations and differ by at most 14 formulations, for Gemini at $N=1,000$.

\end{document}